\documentclass[sigplan,screen,nonacm]{acmart}
\setcopyright{none}

\usepackage{graphicx}
\usepackage{accsupp}
\usepackage{multirow}
\usepackage{amsthm}
\usepackage{mathrsfs}
\usepackage[title]{appendix}
\usepackage{xcolor}
\usepackage{textcomp}
\usepackage{manyfoot}
\usepackage{booktabs}
\usepackage{algorithm}
\usepackage{algorithmicx}
\usepackage{algpseudocode}
\usepackage{listings}
\usepackage{xspace}
\usepackage{glossaries}

\newacronym{ir}{IR}{Intermediate Representation}
\newacronym{ml}{ML}{Machine Learning}
\newacronym{ai}{AI}{Artificial Intelligence}
\newacronym{llm}{LLM}{Large Language Model}
\newacronym{ssa}{SSA}{Static Single Assignment}
\newacronym{scev}{SCEV}{Scalar Evolution}
\newacronym{cfg}{CFG}{Control Flow Graph}
\newacronym{scf}{SCF}{Structured Control Flow}
\newacronym{cse}{CSE}{Common Subexpression Elimination}
\newacronym{dce}{DCE}{Dead Code Elimination}
\newacronym{licm}{LICM}{Loop-Invariant Code Motion}
\newacronym{hpc}{HPC}{High-Performance Computing}
\newacronym{jit}{JIT}{Just-in-Time}
\newacronym{oom}{OOM}{Out of Memory}
\newacronym{hbm}{HBM}{High-Bandwidth Memory}
\newacronym{aogcm}{A/OGCM}{Atmosphere/Ocean General Circulation Model}
\newacronym{ad}{AD}{Automatic Differentiation}

\newcommand{\oceanmodel}{Oceananigans.jl}
\newcommand{\atmomodel}{Breeze.jl\xspace}

\newcommand{\icode}[1]{{\texttt #1}}

\begin{document}

\title[Making Waves in the Cloud: A Paradigm-Shift for Atmosphere and Ocean Modeling through Compiler Technology]{Making Waves in the Cloud: A Paradigm Shift for Atmosphere and Ocean Modeling through Compiler Technology}

\author[Moses et al.]{%
  William~S.~Moses\textsuperscript{1,2},
  Mosè~Giordano\textsuperscript{3},
  Avik~Pal\textsuperscript{4},
  Gregory~Wagner\textsuperscript{4,17},
  Daniel~Kyte-Zable\textsuperscript{18,17},
  Ivan~R.~Ivanov\textsuperscript{20},
  Paul~Berg\textsuperscript{15},
  Johannes~Blaschke\textsuperscript{11},
  Roman~Lee\textsuperscript{11},
  Jules~Merckx\textsuperscript{16},
  Arpit~Jaiswal\textsuperscript{5},
  Joseph~Kump\textsuperscript{6},
  Patrick~Heimbach\textsuperscript{6},
  Rosie~Zou\textsuperscript{2},
  Tongfei~Guo\textsuperscript{2},
  Son~Vu\textsuperscript{7},
  Sergio~Sanchez-Ramirez\textsuperscript{9},
  Simone~Silvestri\textsuperscript{4},
  Nora~Loose\textsuperscript{8},
  Ivan~Ho\textsuperscript{12},
  Vimarsh~Sathia\textsuperscript{1},
  Jan~Hueckelheim\textsuperscript{10},
  Johannes~De~Fine~Licht\textsuperscript{5},
  Kevin~Gleason\textsuperscript{2},
  Ludovic~Räss\textsuperscript{19},
  Gabriel~Baraldi\textsuperscript{13},
  Dhruv~Apte\textsuperscript{6},
  Tobias~Bischoff\textsuperscript{17},
  Lorenzo~Chelini\textsuperscript{5},
  Jacques~Pienaar\textsuperscript{2},
  Gaetan~Lounes\textsuperscript{21},
  Navid~Constantinou\textsuperscript{22},
  William~R.~Magro\textsuperscript{2},
  Michel~Schanen\textsuperscript{10},
  Alexis~Montoison\textsuperscript{10},
  Alan~Edelman\textsuperscript{4},
  Samarth~Narang\textsuperscript{5},
  Tobias~Grosser\textsuperscript{12},
  Keno~Fischer\textsuperscript{13},
  Valentin~Churavy\textsuperscript{14},
  Robert~Hundt\textsuperscript{2},
  Albert~Cohen\textsuperscript{2},
  Iman~Hosseini\textsuperscript{2},
  Vahab~Mirrokni\textsuperscript{2},
  Amin~Vahdat\textsuperscript{2},
  Oleksandr~Zinenko\textsuperscript{2}%
}
\authornote{Correspondence: wsmoses@illinois.edu}
\affiliation{%
  \institution{%
    \textsuperscript{1}UIUC,\hspace{0.25em}
    \textsuperscript{2}Google,\hspace{0.25em}
    \textsuperscript{3}UCL,\hspace{0.25em}
    \textsuperscript{4}MIT,\hspace{0.25em}
    \textsuperscript{5}NVIDIA,\hspace{0.25em}
    \textsuperscript{6}UT Austin,\hspace{0.25em}
    \textsuperscript{7}Brium,\hspace{0.25em}
    \textsuperscript{8}[C]Worthy,\hspace{0.25em}
    \textsuperscript{9}BSC,\hspace{0.25em}
    \textsuperscript{10}Argonne National Laboratory,\hspace{0.25em}
    \textsuperscript{11}Lawrence Berkeley National Laboratory,\hspace{0.25em}
    \textsuperscript{12}Cambridge,\hspace{0.25em}
    \textsuperscript{13}JuliaHub,\hspace{0.25em}
    \textsuperscript{14}Johannes Gutenberg University, Mainz \& University of Augsburg,\hspace{0.25em}
    \textsuperscript{15}BFH,\hspace{0.25em}
    \textsuperscript{16}Ghent University,\hspace{0.25em}
    \textsuperscript{17}Aeolus Labs,\hspace{0.25em}
    \textsuperscript{18}Brown University,\hspace{0.25em}
    \textsuperscript{19}University of Lausanne,\hspace{0.25em}
    \textsuperscript{20}Institute of Science Tokyo,\hspace{0.25em}
    \textsuperscript{21}IRISA,\hspace{0.25em}
    \textsuperscript{22}University of Melbourne%
  }%
  \country{}%
}

\begin{abstract}
  High-resolution climate modeling is one of many examples of scientific workloads that remains impractical to run on cloud AI systems.
  Yet these systems attract the majority of compute infrastructure investment.
  They are built on AI accelerators, are programmable with coarse-grained tensor operations, incompatible with step-by-step physical equations used in geophysical fluid models or similarly-behaved simulations.
  While recent work demonstrated AI-assisted porting of simulation components onto AI programming frameworks targeting these systems, it results in numerical drift, memory overhead and increasing fragmentation of the scientific software ecosystem already poorly staffed by engineers. We solve this by developing deterministic compiler-based technology to automatically and correctly re-target existing, high-level scientific code into distributed and differentiable tensor operations. This enables the first sub-kilometer global ocean and atmosphere dynamical core simulations on AI accelerators that translates seamlessly to HPC supercomputers, scaling to 8192 Cloud TPUs and 8192 GH200 GPUs, directly from a single Julia source devoid of machine learning primitives with minimal modifications.
  Our engine automatically derives the exact adjoint sensitivities needed for sensitivity analysis, parameter calibration, and data assimilation. This work provides the substrate for higher-fidelity Earth models, and potentially other computational physics workloads, thanks to orders-of-magnitude larger amounts of compute available in the cloud.

\end{abstract}

\maketitle

\begin{figure}
  \includegraphics[width=1.0\columnwidth]{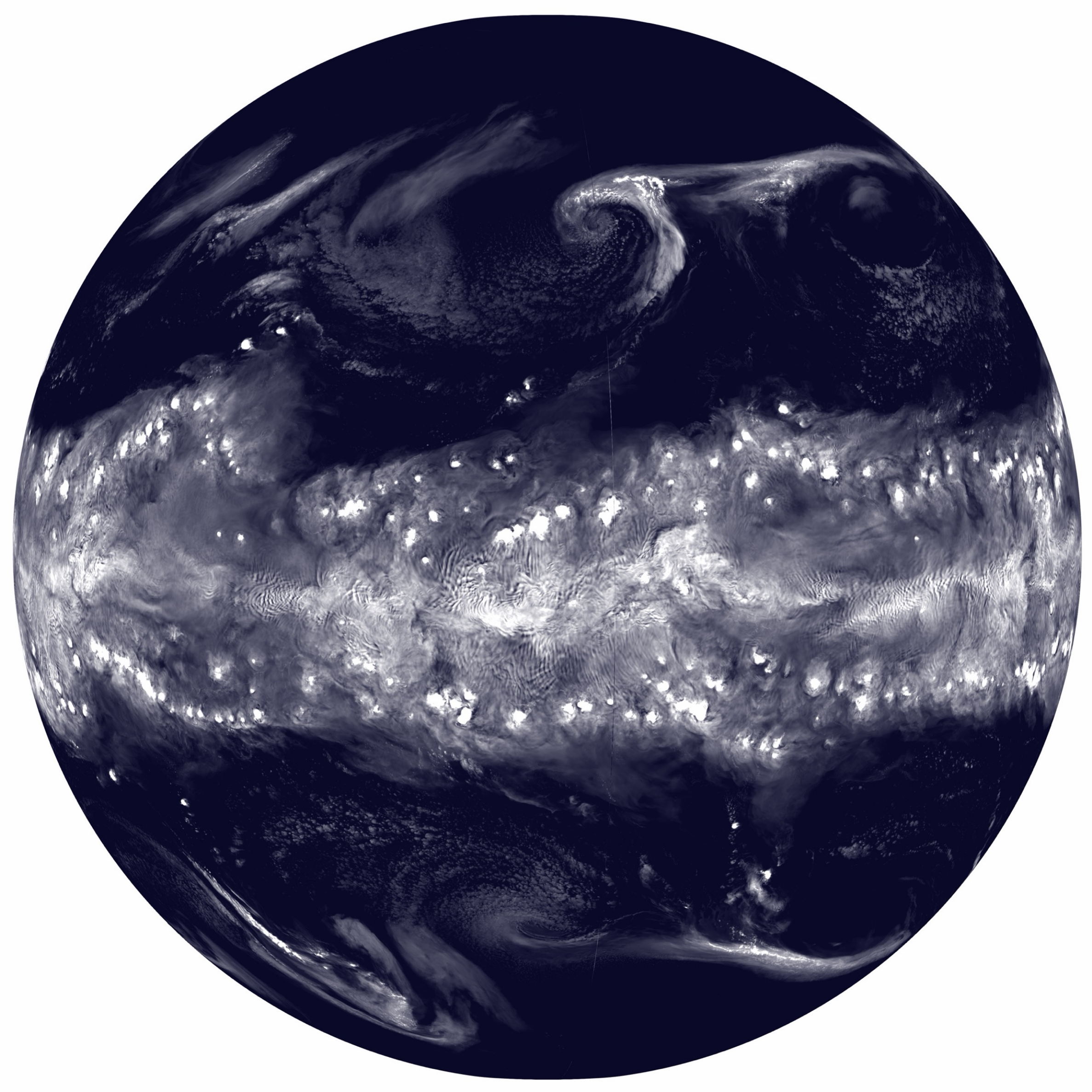}
  \caption{%
    The vertical integral of cloud and rain water in an atmosphere simulation of
    moist baroclinic instability on a latitude-longitude grid spanning from
    $80^\circ$S to $80^\circ$N at $1/24^\circ$ (${\approx}\,4.6$~km) horizontal
    resolution at the equator, reflecting interacting processes ranging from
    planetary scale waves down to convection over the smallest representable
    scales. We used this and a similar ocean setup to benchmark the performance
    of cross-compiled code up to 8192 GPUs and 8192 TPUs, with equatorial
    resolution down to $407$~m.
    \label{fig:lwp}
  }
\end{figure}

\section{Introduction}

High-fidelity climate modeling presents one of the most important computational science problems of today, allowing us to predict and prepare for various scenarios of climate change locally and globally, on a technical, economic and policy level. At its core lie simulations of the fluid dynamics of the ocean and atmosphere on the rotating sphere that dictate the large-scale structure and long-term evolution of Earth’s climate (\autoref{fig:lwp}). Fluid dynamical processes underpin phenomena including equator-to-pole heat transport, wind-driven gyre and buoyancy-driven overturning circulation, coupled atmosphere-ocean processes such as El Ni\~no, turbulent mixing, any many more, all of which affect climate's memory and predictability~\cite{Hasselmann.1976, Emanuel.2017, Vivant.2025}. Influential climate processes cover a wide range of interacting spatial scales~\cite{Haidvogel.2017}, from planetary (10,000 km), synoptic (1000 km), tropical cyclones and ocean geostrophic eddies (10--200 km), atmospheric and ocean (sub)mesoscale convective systems (1--10 km), turbulent diffusion, convective mixing on scales of 10 m, and down to the dissipation of kinetic energy (1 mm). This requires enormous amount of computational resources, often reserving world's largest purpose-built supercomputers for days or weeks. At the current frontier, these models approach horizontal grid spacing of around 1~km~\cite{silvestri2025gpu, wei2024performance, donahue2024exascale,icon-gb25}. Since current \glspl{aogcm} cannot fully resolve all the small-scale processes, they resort to approximations, or parameterizations. This requires repeated simulations for model calibration that, combined with another set of repetitions required to account for uncertainty of future global emissions, exacerbates the demands for computational resources~\cite{Balaji.2021,Hewitt.2022}.

At the same time, the majority of investment into computational infrastructure is currently targeted at the buildout of AI-purposed supercomputers, accessible to the public through the cloud computing paradigm. These systems are based on dedicated chips, or AI accelerators, delivering orders-of-magnitude more computing power but only accepting programs with coarse-grained \gls{ml}-style tensor operations. Recently, Veros~\cite{hafner2021fast} explored using AI software stacks for \glspl{aogcm} while NeuralGCM~\cite{kochkov2024neural} combined an atmospheric GCM and \gls{ml} methods without achieving exascale performance.
However, climate simulation and computational science in general, even if mathematically similar, is not usually expressed in terms of coarse-grain \gls{ml} tensor operations, which locks it out of the possibility to use AI accelerators and thus leverage the computing resources of the cloud, where, e.g., a single pod of Google Cloud TPUs offers a an amount of computational resources comparable to the second-largest in the world El Capitan supercomputer. This problem is apparent even on existing supercomputers as they are increasingly powered by GPUs tailored to \gls{ml} workloads with a special, higher-level programming interface to access high-performance units (Tensor or Matrix Cores), inaccessible to per-step simulation software, even developed recently and in a modern numerics-oriented language such as Julia. The 2026 ACM Gordon Bell Prize in Climate Modeling finalist application SD3 had to reconstruct the entire atmospheric model from scratch in CUDA to achieve 1.5~km resolution~\cite{liang2026sd3} while swLICOM required re-engineering in Kokkos~\cite{trott2021kokkos} to achieve 1~km resolution for ocean simulation~\cite{gmd-19-3317-2026}.

Ocean and atmosphere simulations in particular, and parameterized physics simulations in general, are often based on uncertain inputs and will produce uncertain outputs. To quantify this uncertainty, as well as to calibrate the models and their parameters, scientists usually rely on either ensemble or adjoint approaches. The latter boil down to a reverse-mode differentiation of the model and a consecutive sensitivity analysis of model outputs with respect to inputs. Such approaches have proven successful in operational four-dimensional variational data assimilation (4DVar), state estimation, and inverse modeling~\cite{rabier2000ecmwf,stammer.2002,gmd-8-3071-2015,kostov2021distinct}, but have remained under-explored in the context of \glspl{aogcm}. The main obstacle is the difficulty to develop and maintain derivative versions of the complex, nonlinear forward model, and the time horizon over which the adjoint provides useful, stable gradient information. Reverse-mode differentiation is equally at the core of the gradient descent method where backpropagation serves as the basis of supervised AI training. \glspl{ml} frameworks come with automatic differentiation and AI hardware is designed to support training efficiently, yet scientific simulation cannot readily access it. This abstraction mismatch also precludes further exploration of hybrid, full-model learning approaches in which neural networks are embedded within the physical model and are trained jointly with the model~\cite{sapienza2025differentiableprogrammingdifferentialequations,kochkov2024neural} .

Recently, practitioners turned to \gls{llm}-assisted porting of existing \glspl{aogcm} to \gls{ml} frameworks in hopes to tap into performance resources of AI supercomputers and related software~\cite{koldunov.2026,gentine2026legoesm}. Even when functionally successful, these approaches are non-deterministic and introduce numerical drift. Furthermore, the AI software stack targeting accelerators, having been primarily designed for AI workloads with highly regular, repetitive computations, struggles to provide good performance for \glspl{aogcm} with their localized updates leading to excessive memory use, boundary conditions and halo exchanges and resulting in excessive inter-chip data traffic. Most importantly, these ports are not maintainable or easily correctible by scientists themselves: climate modeling does not use the same abstractions as ML. This mismatch is particularly problematic for \gls{ad} on highly non-linear, borderline non-differentiable models~\cite{huckelheim2024taxonomy}. These ports may also fragment the numeric computation ecosystem already strained in engineering resources.

We propose Reactant, a software system capable of taking pre-existing numerical programs written in Julia (potentially with C/C++ libraries) and automatically execute them on clusters of GPU or AI accelerators with minimal modification by leveraging deterministic compiler technology.
Reactant accepts programs targeting CPU or GPU, with or without manual parallelization using language-specific abstractions or MPI, and recognizes naturally parallel components and other computational primitives as it lifts the program to the coarse-grain tensor primitives used by AI software stacks, moving in the direction opposite to that of traditional compilers. It optimizes these programs for performance both in the initial fine-grained and in the coarse-grained representation. It complements the strategies already available in the AI compilation stack to better suit climate simulation workloads, in particular by optimizing inter-chip communication patterns and optionally including domain-specific rules. Reactant also provides \gls{ad} interleaved with optimization and available on any abstraction level, thus avoiding the pitfalls of \gls{ad} abstraction mismatch. It does so by extending and generalizing the compiler-embedded \gls{ad} framework Enzyme~\cite{moses2020enzyme} that has previously demonstrated strong performance results on CPU, GPU, and TPU~\cite{moses2025:dj4earth,enzyme_gpu} for \gls{ml} and scientific workloads.

Reactant enables first planet-scale sub-kilometer ocean dynamical core simulations to be executed on 8192 Google Cloud Ironwood TPUs, or any other kind of AI accelerator, with minimal, easily implemented changes to the numerical kernels of underlying state-of-the-art model and no changes to their programming paradigms. The model in question, \oceanmodel~\cite{Ramadhan2020, wagner2025high}, is a Julia library for simulating ocean fluid dynamics. It solves the Boussinesq approximation of the Navier-Stokes equations on the rotating sphere using finite volume methods with high-order advection schemes~\cite{silvestri2024new}. It was initially designed for GPU experiments~\cite{silvestri2025gpu} via an abstraction layer that removes GPU vendor details.
Thanks to Reactant, the same software seamlessly runs on 8192 Nvidia GH200 GPUs of the ALPS supercomputer, demonstrating near-ideal weak scaling (doubling the simulation resolution and doubling the amount of computational resources keep the simulation time constant).

A similar, planet-scale atmosphere model, \atmomodel~\cite{wagner2026:breezejl}, supporting both anelastic and compressible dynamics, high-order advection schemes, bulk microphysics, and simulations on both rectilinear and latitude-longitude grids, scaled to 3872 GPUs. Reactant also differentiates through this model, previously only done for the MIT general circulation model (MITgcm) model~\cite{Heimbach2005,Marotzke1999}, to enable sensitivity analysis and gradient-based optimization (data assimilation, parameter and state estimation, surface flux inversion).

Our work addresses the computational resource scarcity problem of large-scale climate simulations by allowing them to run effectively on AI accelerators broadly available through cloud computing providers, without constructing computers dedicated to scientific computing and without abandoning pre-existing software. While this work showcases state-of-the-art \glspl{aogcm} written in Julia targeting GPU and TPU, the entire software stack is trivially extensible: Reactant interfaces with the MLIR \gls{ir} framework~\cite{mlir} of the LLVM compiler infrastructure~\cite{llvm} potentially allowing it to support the majority of legacy (C, C++, Fortran) and modern (Julia, Rust, Swift, Zig) input programming languages~\cite{polygeist}; it interfaces with the OpenXLA project's StableHLO reprsesentation~\cite{stablehlo}, allowing it to target a broad range of AI accelerators (Google Cloud TPUs, AWS Inferentia/Trainium, Graphcore IPUs, Cerebras Wafer-Scale Engines, etc) and the dedicated \glspl{ir} for multi-node scaling~\cite{partir,gspmd}. We expect Reactant to readily support other computational science workloads including numerical methods for solving (partial) differential equations (e.g. finite difference/volume/element methods, discontinuous Galerkin methods, explicit and implicit schemes), linear solvers, spectral methods, etc., though highly-irregular workloads may not see a significant performance boost. We expect the Reactant software stack to enable a larger number of more detailed, higher-fidelity simulations thanks to the rapidly growing availability of AI accelerators in the cloud.

\section{Compiler Framework}

The main innovation of this work is the capability to automatically, thanks to advanced compiler technology, port pre-existing scientific simulation programs written in imperative languages such as Julia for a single or few GPUs to both large-scale supercomputers with any kind of GPUs and to cloud infrastructure with AI-oriented accelerators such as Google Cloud TPUs, with minimal code modifications. This is achieved by lifting the low-level \gls{ir}, LLVM IR~\cite{llvm} commonly used in modern compilers, of the program to a graph-based representation. It uses the extended StableHLO~\cite{stablehlo} operation set through the (also extended) polyhedral model~\cite{polyhedral} of cyclic computation, applying specialized optimization for device retargeting and scaling/distribution developed for this work described below, and lowering the computational graph to the low-level formats accepted by the targeted hardware. Overall, this required modifying the entire compilation stack from the language frontend (leveraging Julia's metaprogramming capability or Clang plugins for C++), through the optimizing middle-end (XLA) and to the device-specific backend (MLIR and derived projects).

Complementary to automated performance portability, automatic differentiation of the simulation code is exercised at the compiler level thus leveraging the above pipelines to produce optimized derivative code, in particular in reverse mode which yields the adjoint or backpropagation operator.

These contributions are illustrated on the ocean and atmosphere models \oceanmodel\ and \atmomodel~\cite{wagner2026:breezejl}. Initially written in Julia with CUDA extensions, we run them on the Alps and Perlmutter supercomputers and on the Google Cloud platform, demonstrating weak scaling. An adjoint-based sensitivity calculation is also illustrated for \atmomodel.

\begin{figure}
  \includegraphics[height=0.9\textheight]{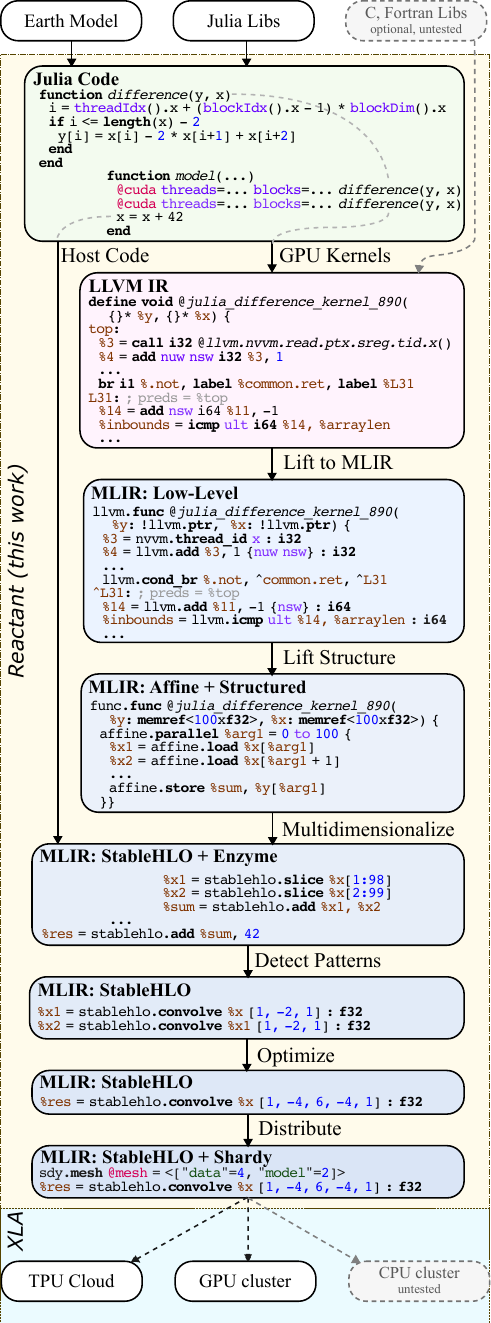}
  \caption{Reactant architecture: CUDA kernels are raised through MLIR to StableHLO. Host and device code are co-optimized before distribution and target code (re)generation.}
\end{figure}

\subsection{Julia Frontend: Reactant.jl}

Our frontend, Reactant.jl, leverages Julia's custom compilation mechanism via abstract interpretation, originally designed for type inference, combined with its multiple dispatch to trace the input program and process it. Specifically, the entry point function is annotated with \icode{\@compile} and is supplied with instances of custom ``traceable'' array or scalar types. Base, standard library, BLAS-style linear algebra and MPI operations are redefined on these types to construct MLIR \gls{ir} from StableHLO or custom dialects through multiple dispatch or abstract interpretation hooks when needed (e.g., control flow). This mechanism is \emph{extensible} allowing the user to define additional functions assuming they can be expressed using MLIR from known dialects. During abstract interpretation, Julia will invoke these IR-constructing methods essentially tracing program execution and, at the end of the function, Reactant will apply the lifting, optimization, distribution and lowering passes described below to produce device-specific code and the corresponding invocation logic that will be inserted into the program.

As with other tracing-based approaches, only the variables declared as traceable and derived ones remain as variables in the generated code. By default, we treat all arrays as traceable and all scalars as non-traceable, meaning they will be evaluated during tracing at compile time and remain fixed. Notably, array shapes are not traced through and remain fixed, which is a prerequisite for using StableHLO operations. The user may explicitly mark other scalars as traceable if desired. If such scalars, including array \emph{elements}, are used in control flow, the corresponding constructs must be annotated with \icode{@trace}, their conditions changed to avoid boolean short-circuiting, and their bodies cleared of \icode{break} and \icode{continue} (due to these not being directly supported in MLIR dialect counterparts) to ensure they persist in the traced code. In practice, such modifications are rare for computational code.

Array mutation is handled transparently for the user by implicitly forming the \gls{ssa} form: during tracing, every Julia variable is associated with the \emph{current} \gls{ssa} value that gets replaced with a new value that would be assigned to it by a mutating operation. This mechanism also detects function arguments that are mutated and ensures the final values are returned from the function after conversion
The mutation mechanism is also customizable by providing MLIR emission logic for elemental types.

\subsection{Handling Foreign Code through Lifting}

When custom GPU kernels are present in the input program, they are typically expressed using the CUDA framework, e.g., using CUDA.jl~\cite{besard2018juliagpu} in Julia. The CUDA programming model expects computation to be specified for a single thread, usually processing one or a small vector of elements, as opposed to processing arrays in pure Julia. Therefore, we rely on a different compilation approach: kernels are converted to LLVM \gls{ir} then lifted to StableHLO as described below before being integrated with the rest of the program outside of the kernel. This process enables retargetability across other GPUs and TPUs.

The LLVM \gls{ir} obtained from the Julia program is lifted through the sequence of progressively higher-level abstractions. First, it is imported into MLIR using its stock LLVM dialect. Calls to CUDA-specific functions, such as \icode{\_\_nv\_fmaf}, or intrinsic operations, such as \icode{nvvm.thread\_id}, are then replaced with retargetable alternatives from the Math and GPU dialects, respectively. The process continues by identifying natural loops in the \gls{cfg} and converting them to explicit \gls{scf} from the eponymous dialect. On this representation, it becomes possible to apply a customized \gls{scev} analysis to (re-)discover loops with counted bounds and inherently multi-dimensional data accesses with quasi-linear subscripts akin to extended polyhedral model~\cite{polyhedral}. Finally, GPU kernel constructs are converted into explicit parallel loops and inlined following~\cite{respecialization}. This part of lifting is building on the approaches developed in Polygeist~\cite{polygeist,raising}.

From this representation, our flow continues the lifting by identifying common computational patterns, such as elementwise and reduction operations, tensor products or convolutions, by simultaneously analyzing loop structure and access patterns made easily accessible by the polyhedral-style format. For example, a loop nest with induction variables \icode{i}, \icode{j} reading from one field indexed by \icode{i}, \icode{j} and another field indexed only by \icode{i}, performing a side-effect free operation such as a floating-point addition \icode{addf} and writing to the latter field is a summation reduction along \icode{j}. These computational patterns reflect the design of the Linalg MLIR dialect~\cite{linalg} and cover the majority
of the source program. Computational patterns are then matched to the corresponding StableHLO~\cite{stablehlo} operations, commonly used for expressing \gls{ml} graphs. Operations that don't match the computational patterns are converted into explicit StableHLO \icode{while} loops around single- or multi-element arithmetic operations as the last resort. The process also involves an implicit \gls{ssa} formation where each write to a field is converted to an \icode{dynamic\_update\_slice} or a similar operation producing a new, immutable value, thus abstracting away specific memory selection from the original code. The \gls{ir} produced by this process is highly suboptimal, in particular, performing all elementwise operations one-by-one instead of fusing them in a single loop.

Operating at the LLVM \gls{ir} level, this approach is not limited to CUDA.jl and may be applied to any language targeting LLVM (C, C++ via clang or Fortran via flang), though demonstrating that is beyond the scope of this work.

\subsection{Optimization}
\label{sec:optimization}

Once the StableHLO \gls{ir} is obtained, our compiler applies over 500 different optimizations loosely organized into the following categories. Optimization prior to remapping apply as part of a compound single pass using MLIR controllable rewriting infrastructure~\cite{transform_dialect} combining the benefits of all rewrites~\cite{click}.

\paragraph{Common Compiler Optimizations}
The following optimizations, commonly found in compilers, are implemented:
\begin{itemize}
  \item \emph{arithmetic simplification} --- common algebraic rules such as $x + 0 \mapsto x$  and $-(-x) \mapsto x$, strength reduction such as $(a/b)/c \mapsto a/(bc)$, etc;
  \item \emph{fastmath} --- if requested by compiler flags, assume \icode{NaN} never appears in the program, enabling floating-point rewrites such as $x - x \mapsto 0$ that are unsound in presence of \icode{NaN}; assume commutativity of floating-point operations; absence of denormals, etc.
  \item \emph{\gls{ssa}-based optimizations} --- constant folding (limited to arrays of certain size to avoid bloat), \gls{cse}, \gls{dce};
  \item \emph{\gls{scf} simplification} --- dead induction variable removal, \gls{licm}, chained mutation batching, all leveraging MLIR's first-class structured control flow.
\end{itemize}

\paragraph{Tensor-Level Work Minimization}
Tensor-level \gls{ir}, especially converted to strongly typed \gls{ssa} form, often contains subsetting (\icode{slice}) or extension/padding (\icode{concat}, \icode{pad}) operations to ensure exact shape matches between operations. Consider a \icode{slice} operation that takes the first half of an array produced by a computational operation and discards the rest. Part of the work performed by the producer is useless, but it cannot be eliminated entirely. Instead, we can apply the producer to \icode{slice}s of the operands to reduce overall work, unless there are other users of the full result.\footnote{There may be a case with multiple users collectively using less than a full tensor, which we do not consider.} Similarly, we can reduce work by avoiding operations on padding when the padding value is the operations neutral or zero element, and pad the result instead. Therefore, we reorder tensor resizing operations with computational operations to decrease the total amount of elements processed by the latter. This can be seen as a \emph{partial} constant propagation and \gls{dce} on tensors.

\paragraph{Tensor-Level Copy Elision}
Another source of redundancy is the memory copy operations that may be required when changing the layout (\icode{reshape}) or size (\icode{concat}) of a tensor. Downstream buffer allocation may or may not elide a copy, but the absence of these operations guarantees that of copies. Therefore, we reorder \icode{reshape} operations towards \emph{layout-flexible} operations, such as tensor products and convolutions until these subsume the \icode{reshape}s. We also strength-reduce \icode{concat} to in-place updates, broadcasts or other operations when possible.

\paragraph{Communication Footprint Minimization}
When targeting a distributed system, tensor data is likely distributed across nodes. In this case, tensor resize and reshape operations result in highly expensive inter-node communication. To reduce its footprint, we keep track of \emph{subtensor provenance}, e.g., the original operation defining a hyperrectangular subset of tensor elements. We then reconstruct a tensor from components locally
and recognize communication patterns common in simulation code such as tensor rotation. We materialize these as dedicated MLIR operations convertible to optimal communication: overlapping subtensors needed by multiple operations are communicated only once.

\subsection{Remapping to Clusters of Accelerators}
\label{sec:remap}
After completing the target-independent optimizations, we proceed to map the generic tensor \gls{ir} to the distributed system of choice. We rely on OpenXLA's Shardy partitioning subsystem and MLIR dialect, derived from gSPMD~\cite{gspmd} and PartIR~\cite{partir}, to annotate tensor for distribution across the nodes in target architecture.
Partitioning transforms StableHLO to introduce explicit communication operations between concurrent nodes. This creates room for additional, target-specific optimization.

\paragraph{Communication Optimization}
With communications visible in the \gls{ir}, we can optimize them and address the most common bottleneck of execution on large-scale distributed systems. We start by performing modified \gls{cse} that identifies common subtensors communicated between nodes repeatedly (thanks to \gls{ssa}, we don't need value analysis) and only keeps the first copy. We proceed to strength-reduce communication operation, avoiding $O(n^2)$ all-to-all communication and leveraging previously identified patterns/operations such as rotate. Finally, we combine multiple potentially unrelated exchanges into one to only have one latency penalty.

\paragraph{Precision Downgrading}
Since most \gls{ml}-oriented accelerators operate on lower-precision types, typically at most \icode{(b)float16}, we provide a capability to emulate higher-precision floating-point via automatic \gls{ir}-level operation rewrites following~\cite{aiken_types,qian2026thinking}.
The downstream XLA compiler may also rely on hardware emulation of these operations if supported.

\paragraph{Leveraging Matrix Cores}
\gls{ml}-oriented accelerators are also tailored towards matrix multiplication operations, yielding $10\times$ more FLOPs on these thanks to specialized hardware units. We are capable of targeting these units in multiple ways. Explicit BLAS calls in the input are directly mapped to equivalent StableHLO operations that target specialized units. Implicit BLAS operations are recognized by our raising flow derived from Polygeist~\cite{raising}. Sliding window operations, such as convolutions or stencils, are rewritten using the implicit GEMM method~\cite{implicit_gemm}.
Furthermore, linear combination of tensors are rewritten as tensor contractions, e.g., $2\mathbf{a} - \mathbf{b}$ where $\mathbf{a}, \mathbf{b}$ are column vectors can be implemented as a matrix multiplication: $[2, -1]^T \times [\mathbf{a}, \mathbf{b}]$. Identical operations on independent tensors may be combined by introducing a batch dimension.

\subsection{AD via Enzyme.jl}
For the \glspl{aogcm} considered here, the AD tool Enzyme \cite{moses2020enzyme} works in concert with Reactant to generate derivative code on the compiler's intermediate representation (IR) rather than the source code itself. Specifically, Enzyme acts on the MLIR and StableHLO of the code generated by Reactant in reverse mode to produce the adjoint, handling mutable memory, custom kernels, and compiler-optimized code. The backward pass is augmented with checkpointing algorithms to manage the memory cost of storing or recomputing the forward trajectory.

\section{Methods}
\label{sec:performance-measured}

We evaluated our approach on the ocean and atmosphere simulations described in \autoref{sec:perf_oceananigans}.
For each experiment, we measured the time required to simulate a loop of 256 time steps on each node with a nanosecond-accurate timer around the GPU kernel launch from the host CPU, to provide a representative time for overall model latency, and reported the minimum time across all nodes~\cite{chen:robust-benchmarking}.
We intentionally excluded the one-off \gls{jit} compilation (measured to be of the order of $1$--$2\%$ of the first loop execution) and other one-time setup costs such as initializing the CUDA or HIP GPU drivers by performing one ``dry run'' invocation of the simulation loop prior to the measured invocation in the same process. Since Julia \gls{jit} compilation comprises a cache for previously compiled functions and driver initialization is only needed once per process, excluding these costs does not affect reported scaling results.  Note that our benchmark results do not include input or output (I/O).

\subsection{Benchmark simulations}
\label{sec:perf_oceananigans}

We use two benchmark simulations that exercise the essential features of ocean and atmosphere dynamical cores for climate, both run on near-global latitude-longitude grids from $80^\circ$S to $80^\circ$N. Throughout the paper we refer to these as the \emph{ocean simulation} and the \emph{atmosphere simulation}.

\begin{figure}
  \centerline{\includegraphics[width=1.1\columnwidth]{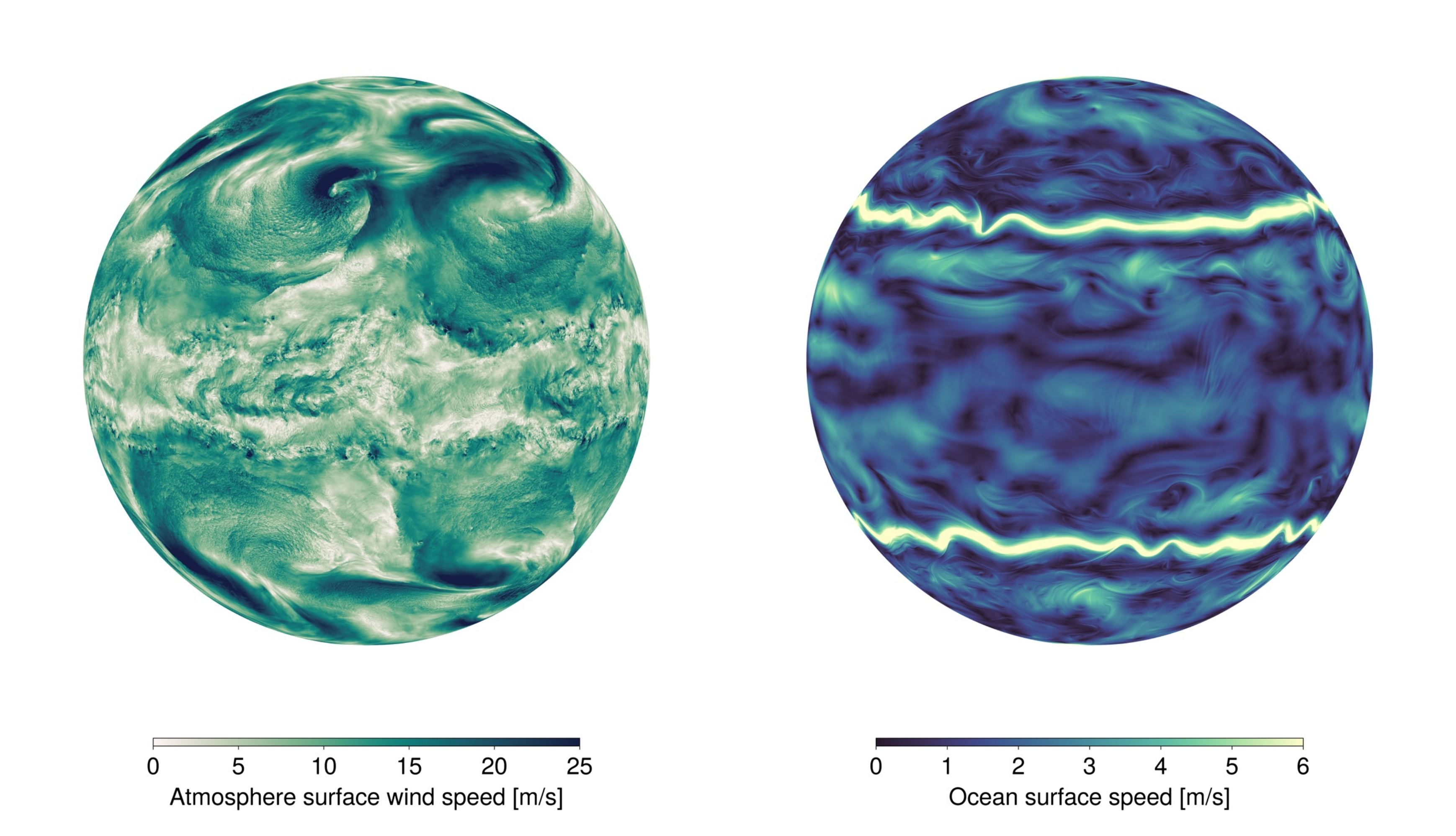}}
  \caption{Surface speed in our atmosphere simulation (left) and ocean simulation (right), both at $1/24^\circ$ resolution.
    \label{fig:baro-instability}
  }
\end{figure}

\paragraph*{Ocean simulation}
We use Oceananigans.jl to simulate baroclinic instability on an aquaplanet. The simulation exercises the split-explicit free surface solver~\cite{silvestri2025gpu}, 5th-order WENO advection schemes \cite{silvestri2024new}, and the 55-term TEOS10 equation of state~\cite{roquet2015accurate}. Surface speed from the ocean simulation is shown in Fig.~\ref{fig:baro-instability} (right).

\paragraph*{Atmosphere simulation}
We use Breeze.jl to run the moist baroclinic instability test case from DCMIP2016~\cite{ullrich2017dcmip2016} with fully explicit compressible dynamics, flux-form WENO advection, 1-moment mixed-phase nonequilibrium microphysics from CloudMicrophysics.jl \cite{cloudmicrophysics_jl} developed by the Climate Modeling Alliance~\cite{yatunin2026clima}, and surface boundary conditions with prescribed SST and bulk fluxes of drag, vapor, and heat via a quadratic drag law with constant coefficients.
The liquid water path (vertically integrated cloud liquid and rain) is shown in Fig.~\ref{fig:lwp}; surface speed is shown in Fig.~\ref{fig:baro-instability} (left).

\begin{figure}
  \BeginAccSupp{method=pdfstringdef,Alt={Side-by-side surface maps for the atmosphere simulation: the initial meridional momentum at the surface on the left, and the adjoint sensitivity of domain-averaged squared temperature density (after two time steps) to the initial surface meridional momentum on the right.}}
  \includegraphics[width=\columnwidth]{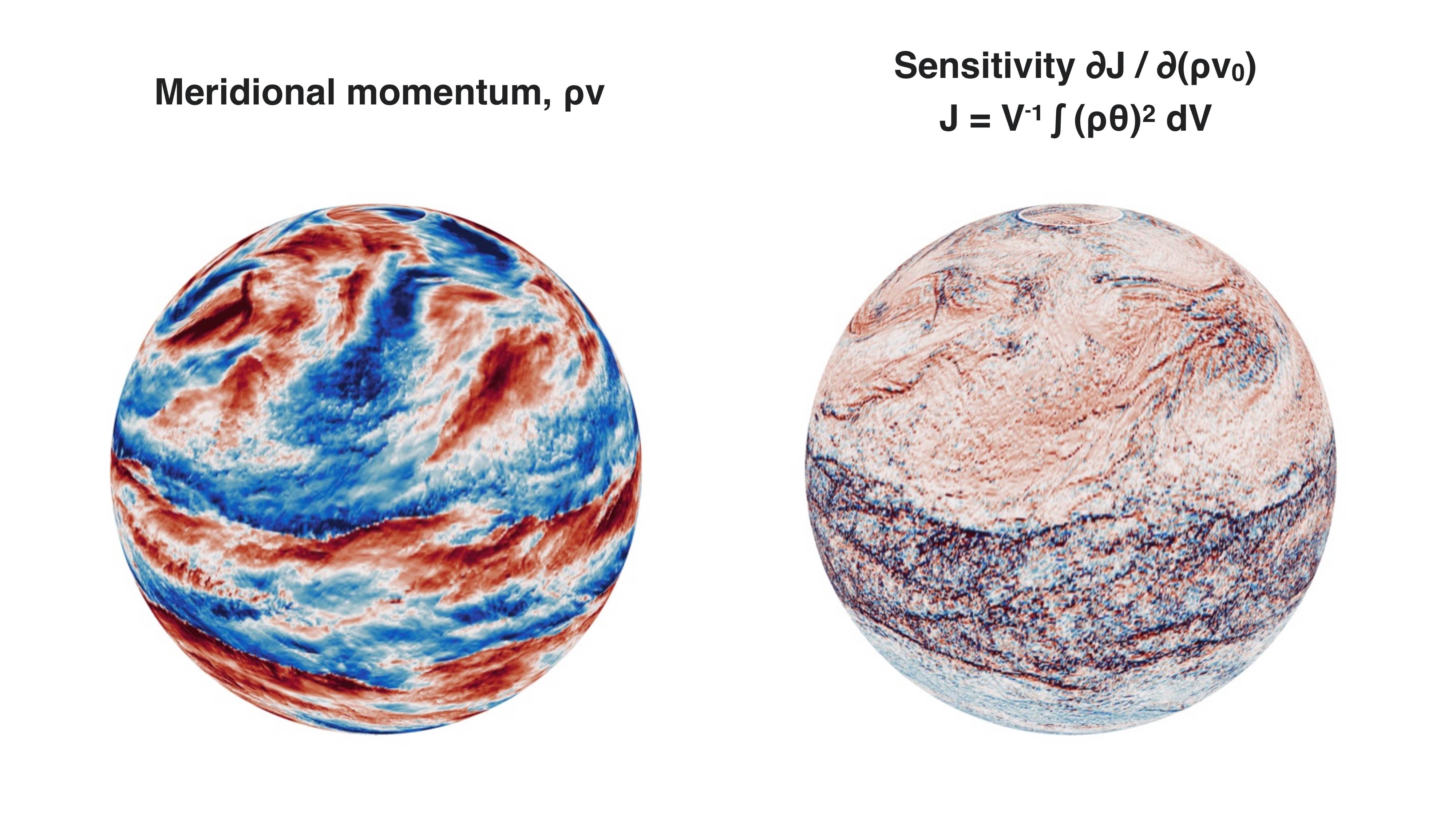}
  \EndAccSupp{}
  \caption{Adjoint sensitivity demonstration for the atmosphere simulation. \textit{Left:}~initial surface meridional momentum. \textit{Right:}~sensitivity of the domain-averaged squared temperature density, evaluated after two time steps, to the initial surface meridional momentum. The sensitivity pattern likely reflects the surface boundary condition, which imposes a sensible heat flux proportional to the air--surface temperature difference and the near-surface wind speed.
    \label{fig:sensitivity}
  }
\end{figure}

\paragraph*{Adjoint sensitivity}
To demonstrate end-to-end differentiability of the atmosphere simulation, we compute the adjoint sensitivity of domain-averaged squared temperature density $V^{-1} \int (\rho \theta)^2 \, \mathrm{d} V$---evaluated after two time steps---to the initial surface meridional momentum, $\rho v(t=0)$.
Figure~\ref{fig:sensitivity} shows the initial meridional momentum at the surface at $z=0$ (left) alongside the resulting sensitivity field at $z=0$ (right). The sensitivity pattern likely reflects the surface boundary condition, which imposes a sensible heat flux proportional to the air--surface temperature difference and the near-surface wind speed.

\subsection{Systems Used to Measure Performance}

\subsubsection{Alps}

The Grace-Hopper partition of Alps at the Swiss National Supercomputing Centre CSCS comprises 2688 nodes each with four NVIDIA GH200 Superchips with 96 GB HBM3 memory, connected by Cray HPE Slingshot-11.
A performance of 435 double-precision PFLOP/s in the HPL benchmark earned it the position \#8 in the November 2025 TOP500 list.

\subsubsection{NERSC Perlmutter}
\label{sec:sys_perlmutter}

Perlmutter is a HPE (Hewlett Packard Enterprise) Cray EX supercomputer
consisting of 1792 GPU accelerated nodes with 1 AMD EPYC 7763 processor and 4 NVIDIA A100 GPUs, 448~TB main and 328~TB GPU memory,
and 3072 CPU-only nodes with 2 processors, all connected by Cray HPE Slingshot-11.
For the purposes of this work, only the GPU nodes were used, with theoretical peak of 69.5 double-precision PFLOP/s.

\subsubsection{Google Cloud TPUs}
Multiple cloud providers include \gls{ml}-specific chips in their offerings, including Google Cloud TPUs, Amazon Inferentia and Trainium, and report performance of individual or small groups of these chips. The total number of these chips, and their cumulative performance, is not disclosed publicly. The available information, e.g.\ Google's blog post about a 9216-chip configuration totaling $42.5$ exaFLOPS at 8-bit precision~\cite{Ironwood}, suggests they largely outperform \gls{hpc} supercomputers, e.g., the current-largest El Capitan with $2.8$ exaFLOPS at 64-bit and $16.7$ exaFLOPS mixed-precision reported.

For our experiments, we accessed a group of 8192 seventh generation Cloud TPUs (Ironwood)\footnote{\url{https://docs.cloud.google.com/tpu/docs/tpu7x}}. Each chip achieves 4614 TFLOPs at FP8 and 2307 TFLOPs at BF16 precision and features 192 GiB \gls{hbm} with 7.37 TB/s bandwidth, putting theoretical peak performance at 37.7 exaFLOPs at FP8 and 18.8 exaFLOPs at BF16 precision. Chips are organized into ``cubes'' of $4 \times 4 \times 4$ units, forming larger groups with individual chips connected in 3D torus topology with up to 9216 chips in a ``pod'' of 144 ``cubes''. Our reservation included ``cubes'' from two distinct ``pods'', using datacenter network to communicate data between them. All experiments use single-precision floats with hardware emulation on the underlying BF16 units.

\section{Results}
\label{sec:pref_results}

\subsection{Weak scaling}
\label{sec:weak-scaling}

\begin{figure}
  \includegraphics[width=\columnwidth]{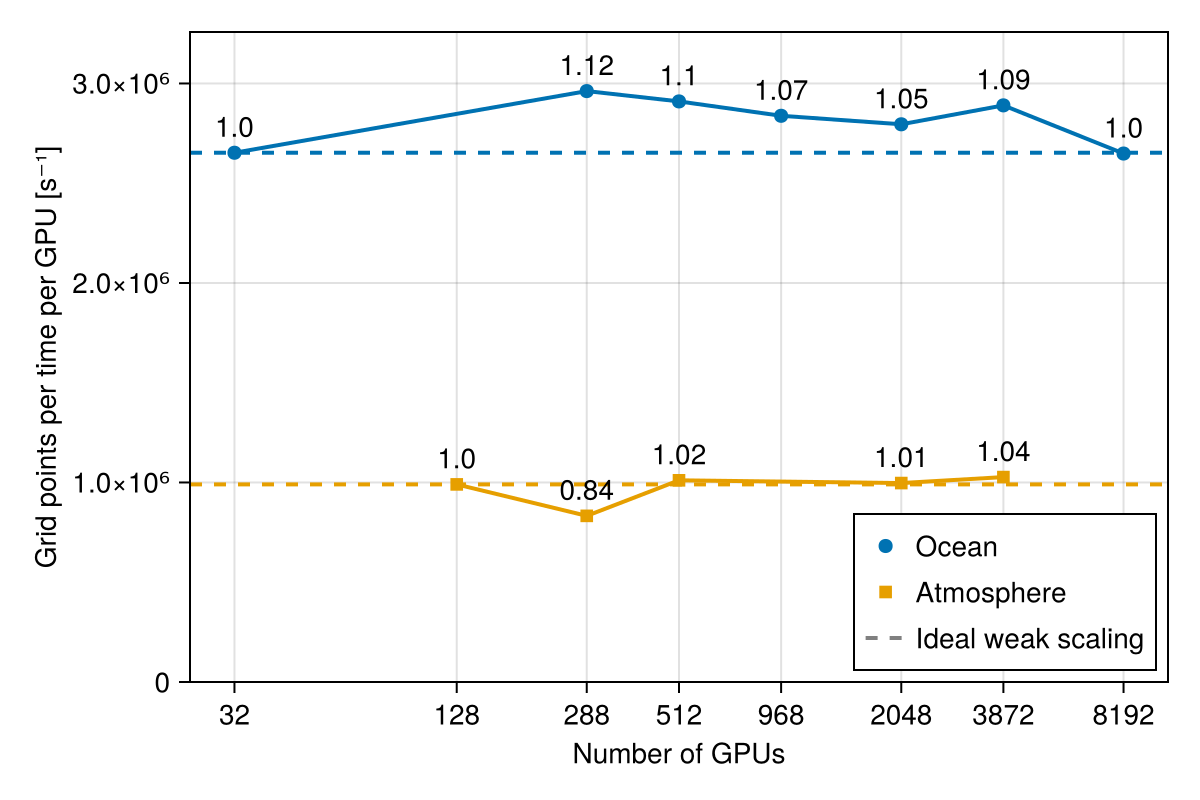}
  \caption{Weak scaling results on Alps for both ocean (double precision) and atmosphere (single precision) models.
    Times are measured over 256 time steps.
    The numbers above the data points indicate parallel efficiency.
  }
  \label{fig:weak-scaling}
\end{figure}

Fig.~\ref{fig:weak-scaling} shows weak scaling results on Alps by reporting the number of global horizontal grid points simulated per unit of time over 256 time steps normalized by the number of GPUs used in each experiment.
We ran the weak scaling tests on Alps employing up to 2048 GPU nodes (8192 NVIDIA GH200) for the ocean simulation (double precision), and 968 nodes (3872 GPUs) for the atmosphere simulation (single precision).
Both models are discretized on a spherical polar grid spanning $-80^\circ$ to $80^\circ$ in latitude and $-180^\circ$ to $180^\circ$ in longitude, with $768 \times 768$ horizontal grid cells per GPU and 64 vertical levels.
The largest configurations correspond to global grids of $98288 \times 49136 \times 64$ on 8192 GPUs (ocean) and $67568 \times 33776 \times 64$ on 3872 GPUs (atmosphere).
This implies that the ocean grid zonal cell size is $\Delta x \approx 407$~m at the equator, contracting to $\Delta x \approx 71$~m at $\pm 80^\circ$ latitude, while the meridional spacing is $\Delta y \approx 362$~m.
On the atmosphere grid, $\Delta x \approx 592$~m at the equator, $\Delta x \approx 103$~m at the domain limits, and $\Delta y \approx 527$~m.
(We note that the latitude-longitude grid is wasteful with degrees of freedom; distributing the same horizontal degrees of freedom onto a full-sphere equiangular cubed-sphere grid would yield cells ranging from $297$ to $353$~m on the ocean and $432$ to $513$~m on the atmosphere.)
Other configurations use fractions of the largest grid sizes and run on a subset of nodes such that the workload per node remains constant.
Both models sustain near-ideal parallel efficiency (consistently ${\geq}\,100\%$), spanning a 256-fold increase in problem size for the ocean and a 30-fold increase for the atmosphere.
(The optimal $1.0$ data point on $8192$ GPUs result from a lucky match between halo size and the platform's parameters.)

\subsection{Ablation}

\begin{figure}
  \includegraphics[width=\columnwidth]{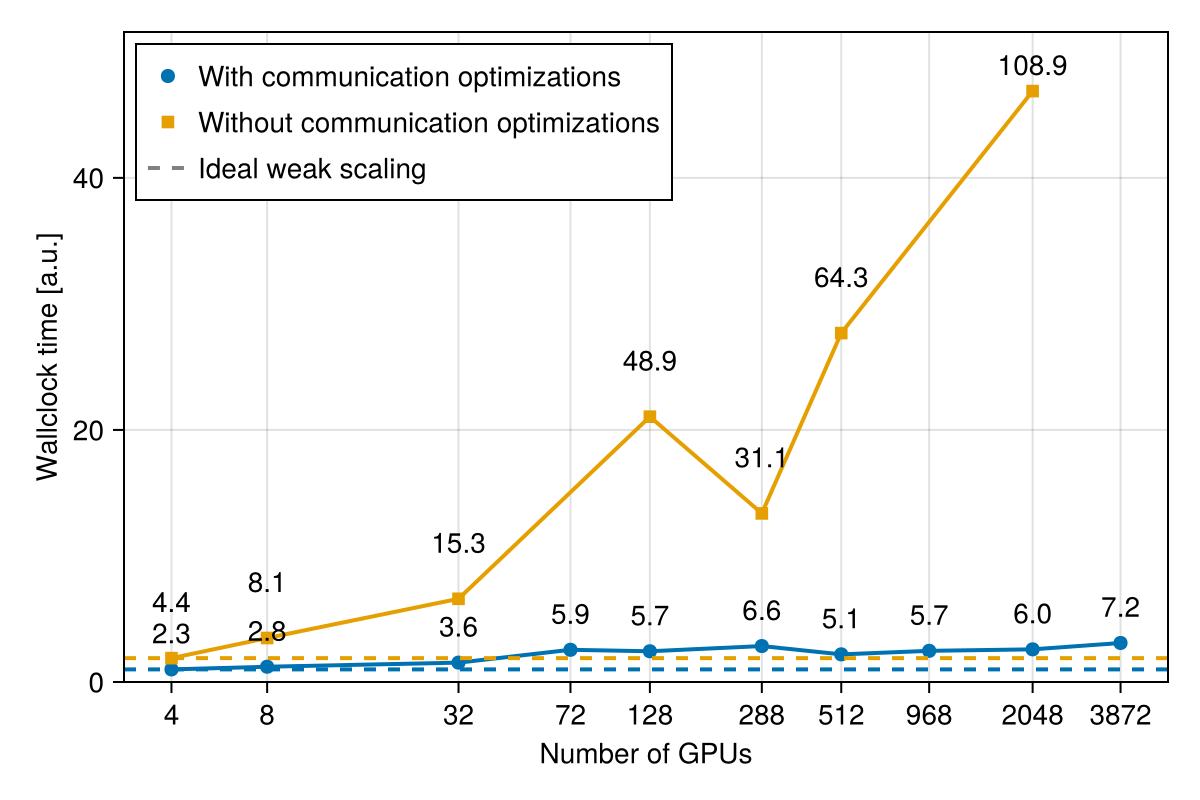}
  \caption{
    Results of weak scaling ablation tests on Perlmutter for the ocean model normalized to the 4-GPU case with communication optimizations turned on.
    Times are measured over 256 timesteps.
    The numbers above the data points indicate the absolute wallclock time in seconds.
  }
  \label{fig:ablation}
\end{figure}

Fig.~\ref{fig:ablation} shows the results of weak scaling ablation tests on Perlmutter by comparing the wall-clock time taken to complete 256 time steps with or without the communication operations described in \autoref{sec:remap}. All times are normalized to that of the 4-GPU (single-node) case with communication optimizations turned on.
We employed up to 968 GPU nodes (3872 NVIDIA A100) for the ocean simulation.
Compared to the weak scaling ocean simulation on Alps, a smaller grid size is used, $256 \times 256$ horizontal grid cells per GPU and 64 vertical levels.
This was done to avoid \gls{oom} errors which otherwise arose ubiquitously when communication optimizations were turned off.
Even with this smaller grid size, three cases still failed with \gls{oom} errors ($72$, $968$ and $3872$ GPUs).
Without communication optimizations, performance degrades significantly at scale. By contrast, with communication optimizations turned on weak scaling is near ideal above 72 GPUs. Parallel efficiency is not as high as was measured on Alps in Fig.~\ref{fig:weak-scaling}, and this may be attributable to the small problem size used in this case and a corresponding increase in the ratio of communication to compute.
Considering the absolute timing (indicated by the numbers above the data points in Fig.~\ref{fig:ablation}), we observe that communication optimizations result in a speedup of nearly a factor of two even in the single node case.

\subsection{Google Cloud Platform}

Performance of Cloud TPU systems is analyzed through a variety of tools including the cloud-level monitoring of the TPU Kubernetes clusters (Google Cloud Monitoring) as well as application-level monitoring through Google's XProf tool, both of which have access to hardware counters and other information. The amount of data generated is quite large (GBs per TPU), and the profiler viewer tools fail to accommodate the size of the traces for in-depth analysis. In this section, we analyze both a fine-grained breakdown of the runtime of the TPU-ified application on a reduced model on a single 4-TPU node (Trillium TPU), as well as the overall runtimes for scaling runs from $64$ up to $8192$ Ironwood TPUs. In the largest run of $8192$ chips, we allocated $1.493$ PiB of \gls{hbm} to store fields, and at peak utilized of 97\% of the TPU cluster, which contained a total of 37.7 FP8 exaFLOPs.

For the in-depth analysis, we break down the largest contributors to execution time in Table~\ref{tab:execution-breakdown}. We see that Reactant successfully detected the convolution-like operations within the stencil computation and raised those into reduction operations; this contributes $35.01\%$ of runtime. Another large fused kernel contributes $19.71\%$ of the runtime. Data layout/movement (concatenate, data formatting, and slice operations) collectively contribute $43.52\%$ of runtime. Inter-device communication contributes less than $0.5\%$ of runtime.

For overall performance, we ran a weak scaling test on increasing TPU chip count. While TPUs can accommodate up to 8192 chips in a single pod, i.e. connected with TPU-specific low-latency interconnects, our reservation shared TPUs across two pods, each of which also had other users on different TPU chips. Thus, the additional overhead due to heterogeneous data center networks can be seen as a jump in the weak scaling overhead going from 4096 to 8192 TPUs. The need for TPUs to align registers to $8 \times 128$ tensor chunks forces additional communications that are not emitted on CPU/GPU. Communication optimizations shown in Figure.~\ref{fig:ablation} need to be be extended to support these constraints, though they already provide a significant speedup.

\begin{figure}
  \includegraphics[width=\columnwidth]{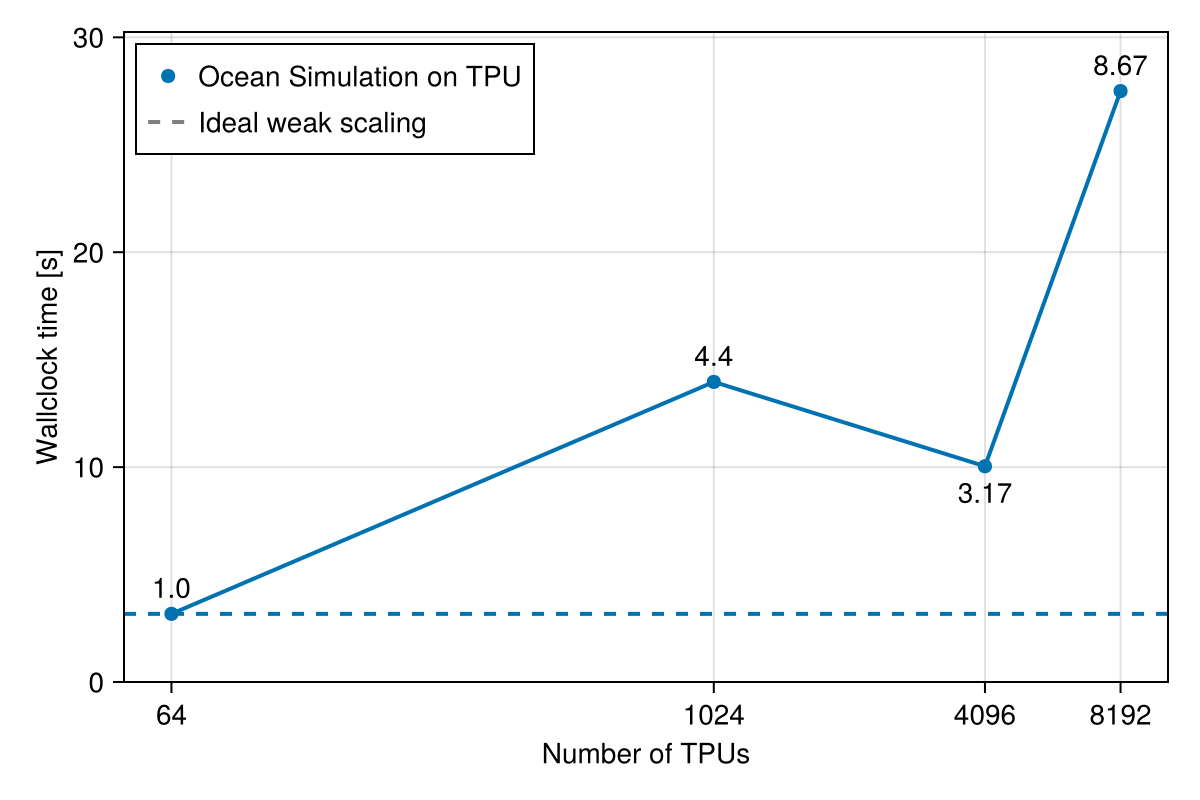}
  \caption{
    Runtime of a weak scaling test on Google Cloud TPUs (work is increased in proportion to number of devices).
  }
  \label{fig:tpu_runtime}
\end{figure}

\begin{table}[ht]
  \centering
  \begin{tabular}{@{}l r@{}}
    \toprule
    \textbf{Operation} & \textbf{Percent of Execution} \\
    \midrule
    Concatenate         & 39.04\% \\
    Reduce-Window       & 35.01\% \\
    Loop-Fusion 1       & 19.71\% \\
    Data Formatting     & 2.89\%  \\
    Slice               & 1.59\%  \\
    X64Combine          & 0.88\%  \\
    Collective-Permute  & 0.48\%  \\
    \bottomrule
  \end{tabular}
  \medskip
  \caption{Breakdown of TPU execution time by operation type, on a single node 4-TPU machine with Trillium chips. The minimum chip count in our Ironwood Kubernetes allocation was 64, so these numbers are computed on a Trillium virtual machine with four chips.}
  \label{tab:execution-breakdown}
\end{table}

\subsection{Performance characterization}
\begin{figure}
  \includegraphics[width=0.99\columnwidth]{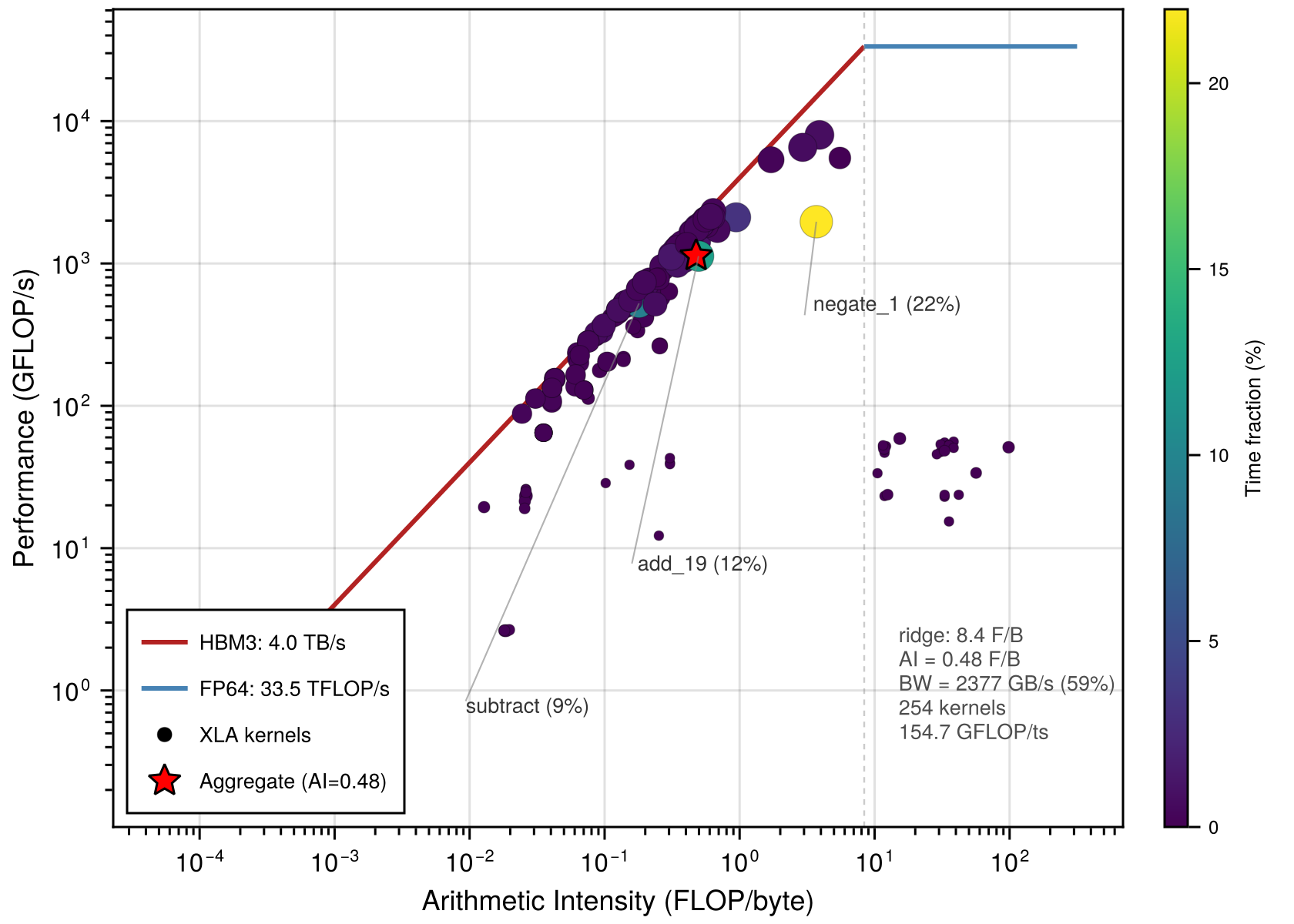}
  \caption{Single-GPU roofline profile of the Reactant-compiled Oceananigans simulation on GH200, obtained with Nsight Compute. Each dot is one of 254 unique XLA kernels, colored by time fraction. The aggregate point (star) sits in the memory-bound regime---Arithmetic Intensity = 0.48 FLOP/byte---achieving 59\% of peak HBM3 bandwidth.
  }
  \label{fig:roofline}
\end{figure}

\begin{figure}
  \includegraphics[width=0.95\columnwidth]{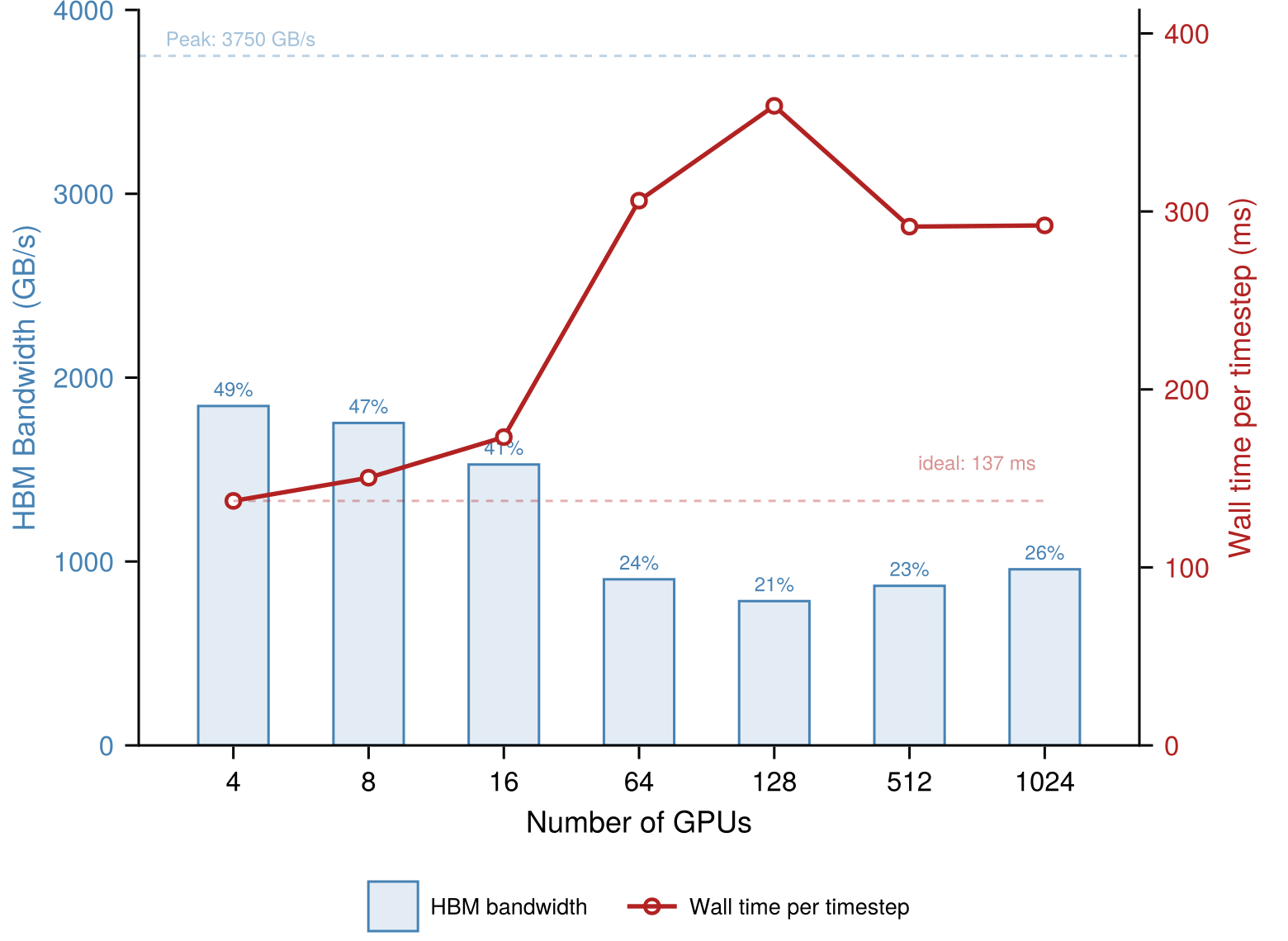}
  \caption{Weak-scaling from 4 to 1024 GH200 GPUs on Alps. Bars show per-GPU bandwidth utilization (left axis); the line shows wall time per timestep (right axis). Wall time increases from 137 ms (4 GPUs) to 292 ms (1024 GPUs) due to communication overhead.
  The full weak scaling results from 32 to 8192 GPUs on Alps are available in Fig.~\ref{fig:weak-scaling}.}
  \label{fig:bw_scaling}
\end{figure}

To complement the weak scaling analysis, we characterize the computational workload of the ocean simulation using hardware-counter profiling (NVIDIA Nsight Compute) on a single GH200 GPU and XLA framework profiling across GPU counts. Figure~\ref{fig:roofline} shows the roofline analysis for a single-GPU execution. The 254 XLA-compiled kernels exhibit an aggregate arithmetic
intensity of 0.48~FLOP/byte and sustain 2377~GB/s of \gls{hbm} bandwidth
(59\% of the 4~TB/s peak), confirming that the workload is firmly memory-bound. Each timestep performs 154.7~GFLOP of FP64 arithmetic (95\% of total FLOPs), corresponding to 28.4\% of FP64 peak, a consequence of the low arithmetic intensity inherent to
finite-volume ocean dynamics on structured grids. Figure~\ref{fig:bw_scaling} shows per-GPU \gls{hbm} bandwidth utilization as a function of GPU count, extracted from XLA device traces. At 4~GPUs (1~node), measured bandwidth reaches $1846$~GB/s (49\% of peak). As the domain is decomposed across nodes, bandwidth utilization decreases to 24\% at 64~GPUs before stabilizing at 21--26\% for 128--1024~GPUs. Framework-level profiling reveals that at 1024~GPUs, halo-exchange collectives (\texttt{collective-permute}) account for approximately 30\% of device time, compared to less than 2\% at
4~GPUs. Despite this communication overhead, the aggregate FP64 throughput reaches 0.57~PFLOP/s at 1024~GPUs. Extrapolating to 8192~GPUs (2048~nodes) at the measured per-GPU efficiency of 1024~GPUs yields an estimated aggregate throughput of ~4.5~PFLOP/s in double precision, assuming the bandwidth utilization plateau near 25\% holds at a larger scale. The simulation
maintains good weak scaling efficiency above 32~GPUs as reported in Section~\ref{sec:weak-scaling}.

\section{Discussion}

Advancing climate modeling requires higher resolution to resolve critical processes, faster and cheaper simulations to enable large ensembles and uncertainty quantification, portable software that runs efficiently on any available hardware including commercial cloud systems, and differentiable simulations that expose gradients for data assimilation, parameter calibration, and learning from observational data. These demands cannot be met with traditional approaches, where each new hardware target requires manual code re-engineering and differentiability must be hand-maintained at substantial engineering cost, often at reduced resolution or with simplified physics.

By compiling and running climate simulations with MLIR at the largest scales, this work opens a path to achieving all four goals at once. First, automatic optimization and communication minimization enable higher resolution by extracting more performance from existing hardware. Second, access to cloud infrastructure---de-facto the largest supercomputers---makes simulations cheaper and more accessible. Third, hardware portability is automatic: the same Julia source runs on different GPUs
and Google Cloud TPUs, and will target future accelerators transparently as compiler backends are added. Fourth, differentiation is automatic: Enzyme differentiates the MLIR representation directly~\cite{enzyme_mlir,Moses.2022f0d}, and the resulting adjoints should inherit the same automatic communication optimizations that deliver primal scaling. This capability underpins gradient-based calibration, data assimilation, and hybrid physics-ML models, and the shared StableHLO representation enables seamless composition with ML frameworks such as JAX.

Prior to this work, exaFLOPs of cloud computing capacity deployed by Google Cloud (TPUs), Amazon AWS (Trainium, Inferentia), and other providers---purpose-built for ML frameworks such as TensorFlow, JAX, and PyTorch---have been largely inaccessible to scientific simulation codes written in C++, Fortran, or Julia. By bridging this abstraction barrier through automated cross-compilation, this work makes that capacity available for high-resolution climate modeling, large ensembles, and adjoint-based uncertainty quantification---dramatically expanding the computational resources accessible to the Earth science community. The same compiler pipeline is not specific to ocean and atmosphere models: it applies to any simulation code targeting LLVM, including Julia and C++, opening a path toward portable, differentiable computational science models that compose freely with ML frameworks. Tangible outcomes beyond the climate simulations reported here include Julia with GPU and TPU acceleration in Google Colab notebooks, and improvements to OpenXLA's distribution and optimization strategies that benefit ML applications as well.

For the wider scientific computing community, this work shows that commercial cloud platforms can successfully be used for large distributed science computations, and that software can effectively be ported between different HPC systems or from HPC to cloud systems using automated approaches.

More specifically for the Earth systems modeling community, our work demonstrates that simulations can be performed at a higher resolution than what would be feasible with conventional HPC systems, by using commercially available cloud platforms. It also shows that the simulation codes no longer need to be tailored to a specific large machine, and that software development can be done by those with significant domain expertise, but less performance-engineering expertise, using a high-level language such as Julia and leaving performance optimization, portability, and scheduling decisions to the compiler infrastructure.

\section*{Acknowledgments}

We thank CSCS, and Google Cloud for granting this project discretionary access to the Alps, and Google Cloud supercomputers.

This work is supported in part by the National Science Foundation under Grant No. 2346519; in part by the Alan Turing Institute; in part by ACE, one of the seven centers in JUMP 2.0, a Semiconductor Research Corporation
(SRC) program sponsored by DARPA; and in part the U.S. Department of Energy, National Nuclear Security Administration under Award Number DE-NA0004266.

Argonne National Laboratory’s work was supported by the U.S. Department of Energy, Assistant Secretary for Environmental Management, Office of Science, under contract DE-AC02-06CH11357.

Supported in part by NSF grant \#2103942.

We thank Eugene Zhulenev, Amit Sabne, Zak Stone,
Bart Chrzaszcz, Tongfei Guo, Kent Steer, Johnny Wang
for thoughtful discussions in preparation of this work.

\bibliographystyle{ACM-Reference-Format}
\bibliography{references,2025-gb-heimbach,churavy}

\end{document}